\documentclass[final,5p,times,twocolumn,nopreprintline]{elsarticle}
\usepackage{graphicx,amsmath,amssymb,amsfonts,booktabs,multirow,url}
\usepackage[subrefformat=parens,farskip=0pt,justification=centering]{subfig}
\usepackage{xcolor,colortbl}
\usepackage[bookmarks=false]{hyperref}
\hypersetup{colorlinks=true,citecolor=blue,linkcolor=blue,urlcolor=blue}
\usepackage{caption,cleveref}
\Crefformat{figure}{Fig.~#2#1#3}
\Crefname{subfigure}{Fig.}{Figs.}
\Crefname{figure}{Fig.}{Figs.}
\Crefformat{table}{Table~#2#1#3}
\newcommand{\setupSubfigCaption}{\captionsetup[subfigure]{labelformat=simple}\renewcommand\thesubfigure{(\alph{subfigure})}}
\definecolor{CUHKorange}{RGB}{244,106,18}
\usepackage{threeparttable}

\usepackage{balance}
\usepackage{array,textcomp,stfloats,makecell,tabularx}
\graphicspath{{figs/}}
\journal{Integration, the VLSI Journal}
\date{}
\begin{document}
\begin{frontmatter}
\title{PDN-Aware Spatio-Temporal Learning for Dynamic IR-Drop Prediction}
\nonumnote{The source code is publicly available at\newline\url{https://github.com/cwr-2001/pdn-irdrop-analysis}.}
\begin{abstract}
    Dynamic IR-Drop analysis is a critical step in power integrity verification and early-stage design optimization. However, conventional vector-based simulation methods incur prohibitive computational costs for large-scale integrated circuits, limiting their applicability in rapid design-space exploration. Recent deep learning approaches mitigate this issue by learning direct mappings from power distributions to IR-Drop. Nevertheless, many existing methods formulate IR-Drop prediction as a generic image-to-image regression problem over power maps alone, without explicitly encoding routed PDN geometry; graph-based alternatives such as PDNNet incorporate PDN connectivity through explicit graph construction and processing.
    To address these limitations, this paper proposes a PDN-aware spatio-temporal learning framework for dynamic IR-Drop prediction. The proposed method rasterizes routed PDN geometries from DEF onto the same grid as power maps and integrates them into a unified CNN pipeline, where M1 supply-rail geometry and node-specific upper-metal stripe geometry provide local and chip-scale structural features selected through training-split statistical analysis. By combining these PDN features with static and temporal power maps, a physically informed yet efficiently processable representation is constructed for IR-Drop estimation.
    To jointly model spatial PDN structure and temporal power dynamics, we design a dual-encoder architecture that separately encodes PDN-aware spatial features and dynamic power sequences, followed by multi-scale adaptive feature fusion. Furthermore, a hotspot-aware optimization strategy is introduced to emphasize signoff-critical regions and improve prediction accuracy in severe IR-Drop areas.
    Separate training and evaluation on CircuitNet-N28 and CircuitNet-N14 show prediction improvements on both evaluated nodes. On CircuitNet-N28, the method reduces NMAE by 12.5\% relative to the strongest NMAE baseline and ranks first on all reported metrics among the compared baselines; on CircuitNet-N14, it further reduces MAE and RMSE by 31.21\% and 17.88\% over DuST, with a 13.00\% SSIM improvement, supporting the applicability of the representation with node-specific upper-metal features under the evaluated data splits.
\end{abstract}


\author[1]{Weiran Chen\fnref{equal}}
\ead{chenweiran2001@mail.ustc.edu.cn}
\author[2]{Jiachen Gao\fnref{equal}}
\ead{jcg@mail.hfut.edu.cn}
\fntext[equal]{These authors contributed equally to this work.}

\affiliation[1]{organization={Shanghai Cambrian Information Technology Co., Ltd.},
    city={Shanghai},
    country={China}}
    
\affiliation[2]{
    organization={School of Microelectronics, Hefei University of Technology},
    city={Hefei},
    state={Anhui},
    country={China}
}

\end{frontmatter}
\section{Introduction}
Power delivery network (PDN) analysis is a cornerstone of physical design signoff \cite{nithin2010dynamic}. The parasitic resistance of the power grid causes voltage degradation when supply current is delivered to standard cells, resulting in localized voltage Drops known as IR-Drop \cite{fang2018machine,chen2026scalable}. Excessive IR-Drop can degrade timing margins, reduce noise immunity, and even lead to functional failures \cite{chhabria2021thermal,chen2025real}. As technology nodes continue to scale and chip power densities increase, ensuring power integrity has become a critical challenge throughout the design flow \cite{pao2020xgbird}.

Dynamic IR-Drop analysis is becoming increasingly important in early-stage design exploration, where engineers must rapidly evaluate alternative floorplans, PDN configurations, and power-distribution strategies before committing to costly implementation iterations \cite{bhatti2021design, xie2020fast, zhou2020gridnet}. Such exploration typically requires repeated assessment of multiple design options under different workload scenarios and power-grid architectures in order to balance power integrity, performance, and implementation cost \cite{ho2019incpird}. Zhou et al. \cite{zhou2021robust} further incorporate electromigration aging into power-grid optimization under target-lifetime IR-Drop constraints, highlighting the role of voltage-drop assessment in reliability-aware PDN design. However, conventional vector-based IR-Drop analysis requires repeatedly solving large sparse circuit equations across many temporal activity windows, imposing substantial computational overhead as design complexity scales \cite{kose2011fast}. As a result, exhaustive PDN evaluation becomes a major bottleneck in design-space exploration, severely restricting the efficiency and breadth of power-delivery optimization. Therefore, there is a pressing need for fast and accurate IR-Drop prediction methods that enable scalable, PDN-aware design exploration while reducing the dependence on expensive signoff-level simulations \cite{kwon2022fast}.

Learning can also assist numerical circuit simulation: Chen et al. \cite{chen2023ordering} use a few-shot model to optimize sparse-matrix ordering in the solver pre-analysis stage. This accelerates the numerical solution workflow, whereas direct IR-Drop prediction learns a mapping from design features to voltage-drop maps.

To accelerate dynamic IR-Drop prediction, machine learning methods have been proposed to bypass these expensive signoff simulations. PowerNet \cite{xie2020powernet} estimates peak dynamic IR-Drop from time-decomposed power maps. MAVIREC \cite{chhabria2021mavirec} uses 3D convolutions to capture switching activity over time and incorporates local PDN features. For static IR-Drop prediction, MAUNet \cite{wang2024maunet} combines multiscale convolutions with attention. More recent dual-path spatio-temporal models, including DuST \cite{fu2025fast} and CTSNet \cite{yang2025ctsnet}, explicitly separate spatial and temporal learning to better capture time-varying switching activities. Despite these advances, many learning-based methods still rely on rasterized power maps alone as the primary input, which only implicitly reflects the underlying PDN and provides limited alignment with routing geometry. To introduce physical inductive bias, PDN-aware learning has emerged as a promising direction. For example, PDNNet \cite{zhao2024pdnnet} models cell--PDN connectivity with a directed PDN graph and combines it with a 3D-CNN branch for dynamic prediction. Such graph-based designs explicitly represent connectivity and require graph construction and message passing. These observations motivate a grid-based representation that combines PDN geometry and power features within a common convolutional pipeline.

We propose a PDN-aware spatio-temporal learning framework that combines routed geometry with static and temporal power features. Lower-level supply rails and upper-layer power stripes are extracted from the Design Exchange Format (DEF) and rasterized onto the power-map grid. A Temporal-Spatial Dual-Encoder separates 2D spatial feature extraction from 3D temporal sequence extraction, and hierarchical Temporal-Spatial Attention Fusion combines the two branches across multiple network stages. The contribution lies in the joint design of the grid-aligned PDN representation and the spatio-temporal prediction pipeline.

The main contributions of this work are summarized as follows:
\begin{itemize}
    \item \textbf{Grid-Based PDN-Aware Feature Modeling:}
    We rasterize SPECIALNETS onto the power-map grid as spatial channels, allowing PDN geometry and power maps to be processed together. Training-split statistical analysis on each node selects M1 supply rails and node-specific upper-metal stripes as a compact, data-driven two-channel representation.

    \item \textbf{Temporal-Spatial Dual-Encoder:}
    We propose a CNN-based dual-tower architecture utilizing Temporal-Spatial Attention Fusion modules. This design integrates spatial PDN geometry with 3D dynamic power sequences for dense IR-Drop prediction.

    \item \textbf{Prediction Accuracy and Model Inference:}
    Experiments on CircuitNet-N28 and CircuitNet-N14 show improved accuracy over the compared baselines and millisecond-scale model inference. Controlled comparisons of the backbone and input features provide evidence for the combined pipeline under the evaluated node-specific data splits.
\end{itemize}

\begin{figure*}[t]
    \centering
    \includegraphics[width=1.0\linewidth]{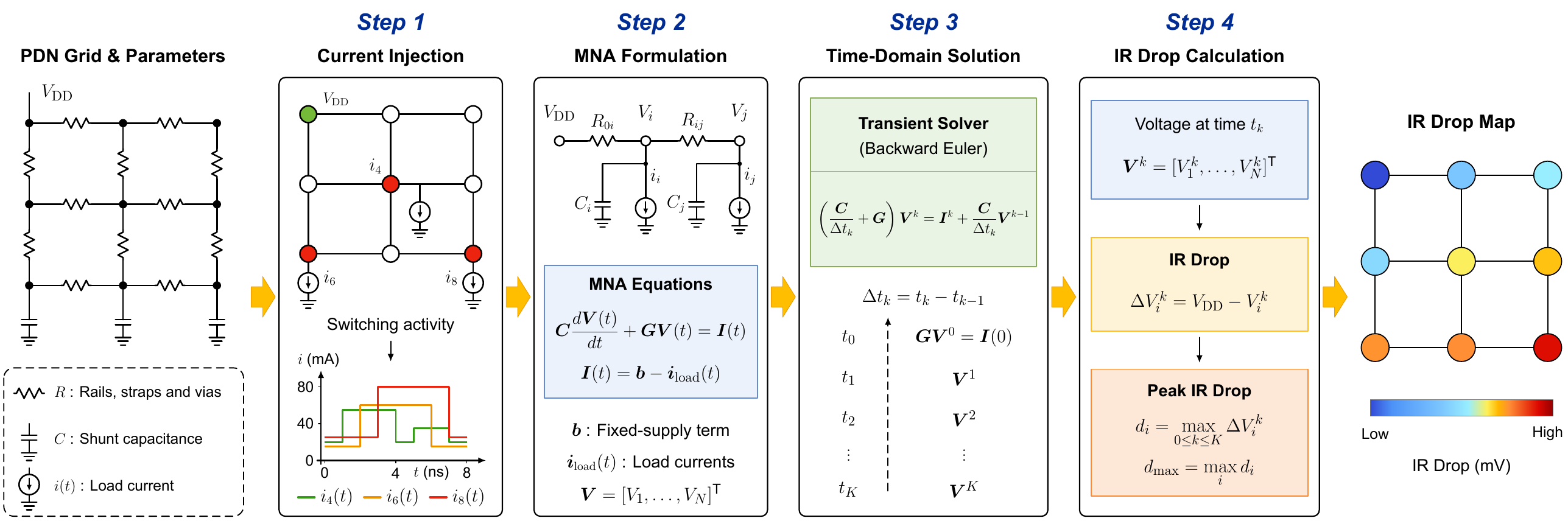}
    \caption{Simulation-based IR-Drop analysis pipeline.}
    \label{fig:ir_Drop_analysis}
    
\end{figure*}
\section{Preliminaries}
\subsection{Dynamic IR Drop Analysis}
Dynamic IR-Drop refers to the transient voltage degradation caused by time-varying switching activities and the finite impedance of the PDN. Unlike static IR-Drop analysis, which assumes time-invariant current consumption, dynamic analysis captures the temporal fluctuations of power demand, thereby providing a more accurate estimation of worst-case voltage violations \cite{chen2022vector, wen2023risk}. Following the methodology adopted in industrial signoff tools such as Voltus \cite{cadence2019power}, under an RC approximation, the PDN is modeled as a distributed network driven by time-dependent current sources extracted from switching activities. Fig.~\ref{fig:ir_Drop_analysis} illustrates this RC-based analysis flow. By applying Modified Nodal Analysis (MNA) \cite{ho1975modified}, the transient behavior of the PDN is governed by:
\begin{equation}
    \mathbf{C}\frac{d\mathbf{V}(t)}{dt} + \mathbf{G}\mathbf{V}(t) = \mathbf{I}(t)
    \label{eq:mna}
\end{equation}
where $\mathbf{G}$ and $\mathbf{C}$ denote the conductance and capacitance matrices of the PDN, respectively; $\mathbf{V}(t)$ contains the unknown internal node voltages after eliminating fixed-voltage supply nodes; and $\mathbf{I}(t)$ is the signed net-injection vector, including the contributions of fixed supply voltages and time-dependent load currents.

For each analysis time step, the voltage drop at node $i$ is defined as:
\begin{equation}
    \Delta V_i(t) = V_{\mathrm{DD}} - V_i(t)
\end{equation}
where $V_{\mathrm{DD}}$ is the ideal supply voltage and $V_i(t)$ is the transient voltage observed at the corresponding PDN node. The resulting IR-Drop map reflects the combined effects of spatial PDN topology and temporal power activity. Regions with concentrated current demand or insufficient power-grid resources tend to exhibit larger voltage drops and are identified as IR-Drop hotspots.

\subsection{Dynamic IR-Drop Prediction}
To alleviate the prohibitive cost of signoff-level simulations, a large body of work has investigated learning-based surrogates for dynamic IR-Drop estimation. These methods primarily differ in how spatial, temporal, and physical information is represented.

\noindent \textbf{Spatial modeling methods.}
Spatial models learn how the distribution of power demand and the layout of the supply network affect local voltage drops. MAUNet \cite{wang2024maunet} combines multiscale convolutions and attention in a U-Net for static IR-Drop prediction. LaRED \cite{yu2025lared} reorganizes power and resistance maps before encoding to preserve layout information.

\noindent \textbf{Spatio-temporal modeling methods.}
PowerNet \cite{xie2020powernet} applies a CNN to each time window and takes the maximum predicted drop at each tile. MAVIREC \cite{chhabria2021mavirec} applies 3D convolutions \cite{wang2023review} to time-decomposed power maps to capture sparse switching activity. It also uses the effective distance from each cell to nearby power-rail via stacks to model local supply conditions. Its regression layer combines learned coefficients with instance-level features to predict the voltage drop at individual cells. More recent approaches \cite{fu2025fast, yang2025ctsnet}, such as DuST and CTSNet, introduce dual-branch designs that separately encode spatial structure and temporal dynamics using attention-based or transformer-based modules, achieving improved robustness in hotspot prediction.

\noindent \textbf{Graph-based PDN-aware methods.}
Beyond power-map-only formulations, PDN-aware methods introduce explicit modeling of power delivery structures. PDNNet \cite{zhao2024pdnnet} constructs a directed graph to represent cell-to-PDN connectivity and integrates graph neural networks with CNN-based temporal feature extractors. This hybrid design provides an explicit structural prior for power propagation modeling. Graph construction and message passing form a distinct processing path from convolution over rasterized maps. The present work instead aligns PDN geometry with the power-map grid for joint convolutional processing.

\subsection{Features for Dynamic IR-Drop Prediction}
Recent deep-learning based approaches formulate dynamic IR-Drop prediction as a spatio-temporal regression problem, where power-related features are used to estimate the resulting voltage-drop distribution. Following the CircuitNet formulation, instance-level power information is accumulated onto uniform grid tiles to generate spatial power maps \cite{chai2023circuitnet, jiang2024circuitnet}. The resulting feature set consists of internal power, switching power, scaled power, total power, and time-decomposed power maps:
\begin{equation}
    power_i \propto p_i
\end{equation}
\begin{equation}
    power_s \propto p_s
\end{equation}
\begin{equation}
    power_{sca} \propto (p_i+p_s)\times r_{tog}+p_l
\end{equation}
\begin{equation}
    power_{all} \propto p_i+p_s+p_l
\end{equation}
\begin{equation}
    power_t[0,19] \propto p_{sca}
    \label{eq:power_features}
\end{equation}
where $p_i$, $p_s$, $p_l$, and $r{\mathrm{tog}}$ denote the internal power, switching power, leakage power, and toggle rate, respectively. Among these features, $\mathrm{power}_i$, $\mathrm{power}_s$, $\mathrm{power}_{\mathrm{sca}}$, and $\mathrm{power}_{\mathrm{all}}$ describe the spatial distribution of power consumption, while $\mathrm{power}_t$ consists of 20 time-decomposed power maps that capture switching activities over a clock cycle. Together, these feature maps provide complementary spatial and temporal information for dynamic IR-Drop prediction.
\section{Methodology}
The framework combines spatio-temporal power features from signoff reports with grid-aligned PDN geometry extracted from routed DEF files. These features form a standardized input tensor for the dual-encoder network, which is trained with a hotspot-aware objective. The following subsections describe feature construction and selection, tensor preparation, network architecture, and optimization.

\subsection{PDN-Aware Feature Construction Framework}
\subsubsection{Spatio-Temporal Power Features}
As detailed previously, we strictly align with the established CircuitNet formulation by utilizing a 24-channel spatio-temporal feature set to represent dynamic power variations. This comprehensive feature set consists of four static spatial density maps and a 20-frame temporal sequence, remaining invariant across all downstream experimental configurations. During final tensor construction, these 24 power channels are directly concatenated with the extracted PDN geometry features to form the complete multi-physics input representation.

\subsubsection{Hierarchical PDN Geometry Rasterization}

The PDN-aware input channels encode routed power-delivery structures on the same gcell grid as the power maps, ensuring spatial alignment. Compared with graph-based PDN encodings such as PDNNet, rasterization keeps PDN and power features on a common grid, simplifying preprocessing and enabling end-to-end CNN learning without separate graph branches. PDN geometries are extracted from the SPECIALNETS section of the routed DEF and projected via area-weighted rasterization, where each pixel value is proportional to the metal area covering the corresponding gcell. Signal routes and non-power structures are excluded.

Modern PDNs are organized hierarchically across multiple routing layers. Upper-level metal layers (e.g., M8 and TM2) provide global current distribution, while M1 FOLLOWPIN rails deliver power directly to standard-cell rows. Since any current supplied to a logic cell must ultimately traverse an M1 rail, both structures are critical to characterizing power delivery.
Unlike sparse upper-metal stripes, M1 FOLLOWPIN rails are distributed across active standard-cell rows. Their area density describes the spatial coverage of local supply rails and can also co-vary with cell placement and power demand. To represent local rail geometry and chip-scale stripe geometry, two geometric maps are constructed: the M1 FOLLOWPIN density map ($\mathbf{F}_{\mathrm{M1}}$) and the upper-metal stripe density map ($\mathbf{F}_{\mathrm{M_x}}$), where $M_x$ denotes the dominant global power-distribution layer for a given technology node.

\subsubsection{M1-Guided Spatial Masking for Stripe Localization}
Upper-metal STRIPE structures can extend beyond grid cells containing local supply rails. To emphasize their spatial overlap with cell-row supply regions, we apply an M1-guided geometric mask:

\begin{equation}
    \mathbf{F}_{\mathrm{M_x\_Mask}} =
    \mathbf{F}_{\mathrm{M_x}}
    \odot
    \mathbb{1}\!\left(\mathbf{F}_{\mathrm{M1}}>0\right),
\end{equation}

where $\odot$ denotes the element-wise Hadamard product, $\mathbb{1}(\cdot)$ is the indicator function. This operation retains upper-metal geometry in grid cells containing local M1 rails. It encodes spatial overlap, without explicitly reconstructing electrical conductance or inter-layer connectivity.

The choice of the upper-metal layer $M_x$ is technology-node dependent. In CircuitNet-N28, M8 STRIPE serves as the primary global power-distribution layer. For CircuitNet-N14, the TM2 stripe layer is adopted as the corresponding upper-level PDN feature. Intermediate layers such as M6 exhibit lower stripe density and limited spatial coverage, and are therefore considered only in exploratory ablation studies.

\subsubsection{Data-Driven PDN Feature Analysis}
The final selection of the two-channel PDN structural layout is justified through a large-scale statistical analysis conducted exclusively on the CircuitNet training splits across N28 and N14 technology nodes. For each design instance, parsed PDN masks are rasterized onto a uniform $256\times256$ grid and pixel-wise aligned with the corresponding signoff IR-Drop labels. Dynamic IR-Drop maps exhibit a bi-modal structure---smooth background degradation punctuated by sparse, heavy-tailed hotspots---that motivates a three-tier empirical justification: (i)~\emph{design-level} association via Spearman/Pearson correlation to anchor the background channel; (ii)~\emph{pixel-level} hotspot localization via precision, recall, and F1 to validate the upper-metal stripe channel; and (iii)~\emph{distribution-level} separation via Cohen's $d$ and Wasserstein distance to quantify in-mask versus out-of-mask IR-Drop shifts. Feature redundancy and mutual-information analyses further confirm that the selected channel pair is complementary rather than redundant.

\paragraph{Design-Level Association}
For each design, the flattened PDN mask and IR-Drop map are treated as paired pixel vectors; Spearman $\rho$ and Pearson $r$ are computed per instance and averaged over the training split. Spearman $\rho$ is preferred for capturing monotonic but non-linear trends under heavy-tailed outliers.

\begin{table}[t]
\centering
\small
\caption{Design-level PDN--IR-Drop association on CircuitNet.}
\label{tab:design-tier}
\begin{threeparttable}
\begin{tabular}{clrrr}
\toprule
Node & Mask & Coverage & Spearman $\rho$ & Pearson $r$ \\
\midrule
\multirow{4}{*}{N28} & M1      & 36.1\% & \textbf{0.1320} & \textbf{0.1578} \\
    & M6                  & 8.1\%  & 0.0406          & 0.0448 \\
    & M8                  & 21.7\% & 0.0735          & 0.0700 \\
    & M6 $\cup$ M8        & 27.95\% & 0.0843          & 0.0838 \\
\midrule
\multirow{4}{*}{N14} & M1      & 60.0\% & \textbf{0.6996} & \textbf{0.7744} \\
    & M6                  & 0.5\%  & 0.0419          & 0.0392 \\
    & TM2                 & 14.8\% & 0.2095          & 0.2320 \\
    & M6 $\cup$ TM2       & 15.2\% & 0.2123          & 0.2343 \\
\bottomrule
\end{tabular}
\begin{tablenotes}[flushleft]
\item \textit{Note:} Metrics are computed per design on flattened $256\times256$ pixel vectors and averaged over the train split.
\end{tablenotes}
\end{threeparttable}
\end{table}

\Cref{tab:design-tier} compares design-level rank association between PDN masks and IR-Drop labels on the training split.
Within each design, Spearman $\rho$ indicates whether denser mask coverage monotonically co-varies with higher IR-Drop pixel ranks.
Follow-pin density consistently provides the strongest single-layer ordering prior on both nodes, whereas stripe layers, especially sparse intermediate routing, contribute comparatively weak monotonic signals.
This background-channel advantage is more evident on N14, where broader cell-rail coverage tightens the ordering between follow-pin density and IR-Drop.
M1 \mbox{\texttt{FOLLOWPIN}} is therefore adopted as Channel~0 to anchor background IR-Drop variation.

\paragraph{Pixel-Level Hotspot Localization}
Hotspot pixels are defined as the top 10\% highest IR-Drop values within each design; mask-covered pixels ($\text{mask}>0$) serve as PDN-based hotspot predictions. We report precision, recall, and F1 score under the resulting $\sim$10:90 hotspot-to-background class imbalance. The F1 score is defined as
\begin{equation}
F_1 = \frac{2 \times \text{Precision} \times \text{Recall}}{\text{Precision} + \text{Recall}},
\end{equation}
where $\text{Precision} = \frac{TP}{TP + FP}$ and $\text{Recall} = \frac{TP}{TP + FN}$.

\Cref{tab:pixel-tier} reports N28 pixel-level results under the top-10\% hotspot criterion. M1 FOLLOWPIN attains moderate recall but lower F1, reflecting its role as a broad background correlate rather than a hotspot-localization feature. In contrast, M8 STRIPE achieves the best single-layer hotspot localization, substantially outperforming M6. Although the $M_6 \cup M_8$ union attains higher recall through wider coverage, its F1 remains below M8 alone, indicating that the global distribution layer provides the most informative spatial prior for tail violations on N28.

\begin{table}[t]
\centering
\small
\caption{Pixel-level hotspot localization on CircuitNet.}
\label{tab:pixel-tier}
\begin{threeparttable}
\begin{tabular}{clrrr}
\toprule
Node & Mask & Precision & Recall & F1 \\
\midrule
\multirow{4}{*}{N28} 
    & M1 & 12.48\% & 45.07\% & 0.194 \\
    & M6             & 11.44\% & 9.14\% & 0.101 \\
    & M8             & 17.18\% & 37.40\% & 0.232 \\
    & M6 $\cup$ M8   & 15.50\% & 43.25\% & 0.225 \\
\midrule
\multirow{4}{*}{N14} 
    & M1 & 17.25\% & 99.53\% & 0.293 \\
    & M6             & 10.30\% & 1.07\%  & 0.019 \\
    & TM2            & 7.87\%  & 13.12\% & 0.091 \\
    & M6 $\cup$ TM2  & 8.11\%  & 13.83\% & 0.095 \\
\bottomrule
\end{tabular}
\end{threeparttable}
\end{table}

In CircuitNet-N14, global power distribution is primarily supported by TM2 stripes. As shown in Tables~\ref{tab:design-tier} and~\ref{tab:pixel-tier}, M1 FOLLOWPIN exhibits the strongest correlation with IR-Drop and achieves a hotspot recall of 99.53\%, providing a broad spatial representation of local supply rails.

Among the upper-metal candidates, TM2 offers substantially wider spatial coverage than M6 (14.8\% versus 0.5\%), with higher recall (13.12\% versus 1.07\%) and F1 (0.091 versus 0.019). Its Spearman and Pearson correlations also reach 0.2095 and 0.2320, respectively, indicating a stronger association with the spatial distribution of IR-Drop. Combining M6 with TM2 increases coverage by only 0.4 percentage points and F1 by 0.004, while yielding similarly small gains in both correlation coefficients.

These observations favor TM2 as a compact representation of upper-metal power distribution. Together, M1 and TM2 capture complementary aspects of the hierarchical PDN geometry, covering local cell-level supply rails and global power-distribution stripes, respectively.

\paragraph{Distribution-Level Separation}
Beyond correlation and hotspot overlap, we compare IR-Drop distributions inside ($\text{mask}>0$) versus outside PDN-covered regions. On N28, M1 FOLLOWPIN yields the largest effect size, with in-mask mean IR-Drop $0.183$ versus $0.113$ outside; M8 stripes show moderate separation. On N14, the contrast is sharper: M1 attains $d=2.95$, while TM2 confirms statistically distinct stripe interiors. Notably, TM2 coverage correlates negatively with per-design $P99$ IR-Drop. This is a design-level association and does not establish the pixel-level location or cause of severe violations.

\begin{table}[t]
\centering
\small
\caption{Feature informativeness and complementarity analysis for candidate upper-metal layers.}
\label{tab:feature-selection}
\begin{threeparttable}
\begin{tabular}{cccc}
\toprule
Node & Layer & MI$\uparrow$ & $\Delta I \uparrow$ \\
\midrule
\multirow{2}{*}{N28} & M6  & $0.0085 \pm 0.0047$ & $0.0122 \pm 0.0054$ \\
    & M8  & $0.0170 \pm 0.0104$ & $0.0213 \pm 0.0109$ \\
\midrule
\multirow{2}{*}{N14} & M6  & $0.0023 \pm 0.0027$ & $0.0028 \pm 0.0032$ \\
    & TM2 & $0.0073 \pm 0.0050$ & $0.0118 \pm 0.0061$ \\
\bottomrule
\end{tabular}
\end{threeparttable}
\end{table}

\paragraph{Feature Informativeness and Complementarity}
The selection of the upper-metal PDN layer is a critical design choice for constructing the proposed PDN-aware representation. Although multiple routing layers participate in power delivery, not all layers provide equally useful information for dynamic IR-Drop prediction. Therefore, we conduct a quantitative feature-selection procedure to identify the upper-metal layer that is both informative with respect to IR-Drop labels and complementary to the local M1 supply structure.
For each candidate PDN layer $F$, two metrics are evaluated:
\begin{itemize}
\item \textbf{Mutual Information (MI):} measures the statistical dependency between the candidate PDN feature and the IR-Drop label, reflecting the amount of label-related information contained in the layer.
\item \textbf{Incremental Mutual Information ($\Delta I$):} measures the additional label-related information obtained after augmenting the baseline M1 representation with the candidate layer. 
\end{itemize}

\begin{samepage}
In the evaluation, each PDN layer is rasterized into a binary mask, and 4,096 pixels are randomly sampled from each design using a fixed random seed. Since the IR-Drop label $Y$ is continuous, it is discretized into 20 quantile bins before mutual information estimation. The mutual information of a candidate feature is computed as $I(F;Y)$, where $F$ denotes the binary mask of the candidate PDN layer and $Y$ denotes the discretized IR-Drop label.
\par\end{samepage}
To evaluate complementarity beyond the local supply information already captured by M1, we define the incremental mutual information as
\begin{equation}
\Delta I(F) = I(\mathrm{M1},F;Y) - I(\mathrm{M1};Y),
\end{equation}
where $I(\cdot;Y)$ denotes the mutual information between the corresponding feature set and the discretized IR-Drop label. This quantity is equivalent to the conditional mutual information $I(F;Y|\mathrm{M1})$. A larger $\Delta I$ indicates that the candidate layer contributes more complementary IR-Drop-related information beyond the baseline M1 representation. Thus, a desirable upper-metal layer should exhibit both high MI and high $\Delta I$.

As summarized in \Cref{tab:feature-selection}, M8 and TM2 consistently exhibit higher MI and incremental MI than M6 on their respective technology nodes. On CircuitNet-N28, the MI and $\Delta I$ of M8 are 2.00 and 1.75 times those of M6, respectively. On CircuitNet-N14, the corresponding ratios for TM2 reach 3.17 and 4.21, respectively. The higher MI reflects a stronger statistical dependence between upper-metal stripe distributions and IR-Drop patterns, while the higher $\Delta I$ indicates that these layers provide additional information beyond that captured by M1 supply rails. These consistent trends across both technology nodes support the selection of M8 and TM2 as complementary PDN features for N28 and N14, respectively.

\paragraph{Final Channel Layout Selection}
Based on the above informativeness and complementarity analysis, a standardized two-channel PDN representation is adopted throughout this work. Channel~0 is fixed as the M1 FOLLOWPIN layer, which directly reflects the local power-delivery structures adjacent to standard cells and consistently exhibits the strongest association with IR-Drop behavior across technology nodes. Channel~1 is selected as the dominant upper-metal distribution layer, namely M8 for N28 and TM2 for N14.
The selected upper-metal layers provide higher MI and incremental label information than M6 in the reported analysis. The resulting representation is {M1, M8} for N28 and {M1, TM2} for N14. These associations support the selected geometry as a predictive input; they do not establish an electrical or causal mechanism independent of power demand.

\subsection{Tensor Construction from the Selected Representation}
Having fixed the two-channel PDN representation, we next describe how it is packed with the remaining electrical features into the training tensor used by the released implementation. For the main N28 setting, the feature tensor is constructed as
\begin{equation}
    \mathbf{X}
    =
    [
    \mathbf{F}_{\mathrm{M1}},
    \mathbf{F}_{\mathrm{M8\_Mask}},
    \mathbf{P}_{i},
    \mathbf{P}_{s},
    \mathbf{P}_{\mathrm{sca}},
    \mathbf{P}_{\mathrm{all}},
    \mathbf{P}_{t}^{1},\ldots,\mathbf{P}_{t}^{20}
    ],
\end{equation}
yielding a 26-channel tensor. For N14, $\mathbf{F}_{\mathrm{M8\_Mask}}$ is replaced by $\mathbf{F}_{\mathrm{TM2\_Mask}}$. Across all experimental configurations, the trailing 20 channels always correspond to the time-decomposed power sequence $\mathbf{P}_{t}^{1},\ldots,\mathbf{P}_{t}^{20}$, while the leading channels encode spatial context whose count $C_{s}=C-20$ varies with the selected PDN representation ($C_{s}=4$ for power-only inputs, $C_{s}=5$ with M1 only, and $C_{s}=6$ with M1 plus the node-specific upper-metal mask). Each channel is resized to $256\times256$ and normalized independently to $[0,1]$. The label map is clipped to $[10^{-6},50]$ and log-normalized as
\begin{equation}
    \mathbf{Y}
    =
    \frac{\log_{10}(\mathrm{IR})+6}
    {\log_{10}(50)+6}.
\end{equation}
The dataset loader converts each sample from HWC to CHW and then inserts a singleton modality dimension. Therefore, a batched input has shape
\begin{equation}
    \mathbf{X}\in\mathbb{R}^{B\times1\times C\times256\times256}.
\end{equation}
Following the TSDE input design used in our experiments, the trailing 20 channels are routed to the 3D temporal branch as a fixed-length switching sequence, whereas all preceding $C_{s}$ channels are routed to the 2D spatial branch to encode PDN geometry and static power distributions.

\subsection{Temporal-Spatial Dual-Encoder Network}
\subsubsection{Dual-Encoder Overview}
\begin{figure*}[t]
    \centering
    \includegraphics[width=0.95\linewidth]{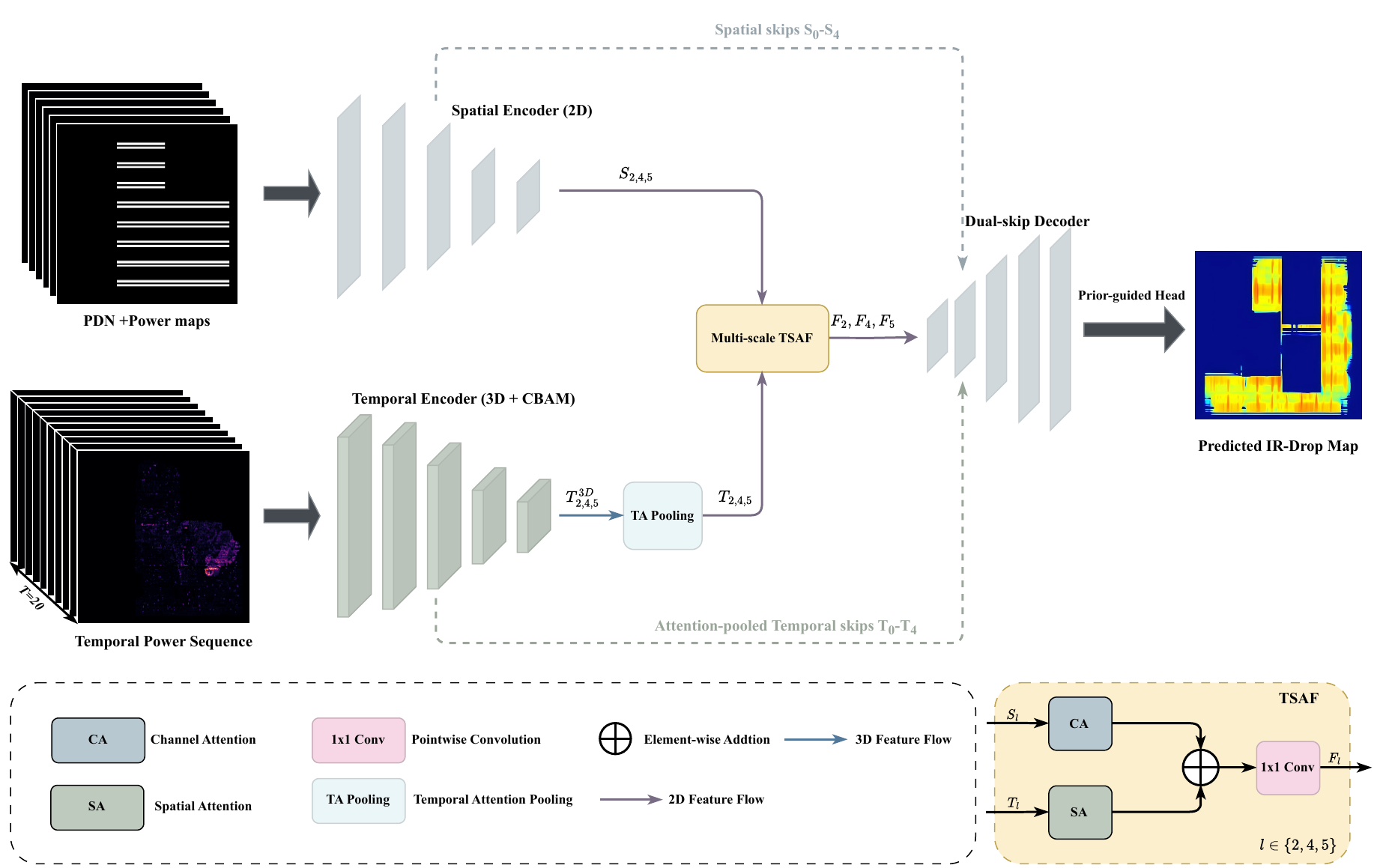}
    \caption{Overall architecture of the proposed TSDE network.}
    \label{fig:tsde-arch}
    
\end{figure*}

Given the normalized tensor, dynamic IR-Drop prediction is formulated as dense regression:
\begin{equation}
    \hat{\mathbf{Y}}=f_{\theta}(\mathbf{X}),\quad
    \hat{\mathbf{Y}}\in\mathbb{R}^{256\times256}.
\end{equation}
As illustrated in Fig.~\ref{fig:tsde-arch}, the proposed network is implemented as TSDE, a Temporal-Spatial Dual-Encoder architecture with five encoding stages. The spatial branch uses 2D convolutions to model local PDN and power-map topology, while the temporal branch uses 3D convolutions to preserve inter-channel temporal structure. The two branches are fused by Temporal-Spatial Attention Fusion modules and reconstructed by a dual-skip decoder.

In the forward pass, TSDE partitions the five-dimensional input along the channel axis as
\begin{equation}
\begin{aligned}
    \mathbf{X}_{s} &= \mathbf{X}_{:,\,0,\,0:C_{s},\,:,:},\\
    \mathbf{X}_{t} &= \mathbf{X}_{:,:,\,C_{s}:C,\,:,:}.
\end{aligned}
\end{equation}
Here, channel slices use zero-based, half-open indexing, with $C_{t}=20$ and $C_{s}=C-C_{t}$. Selecting index zero on the singleton modality axis gives $\mathbf{X}_{s}\in\mathbb{R}^{B\times C_{s}\times H\times W}$ for the 2D spatial branch. Retaining this axis gives $\mathbf{X}_{t}\in\mathbb{R}^{B\times1\times C_{t}\times H\times W}$ for the 3D temporal branch, where $H=W=256$. The spatial stem maps $\mathbf{X}_{s}$ into 64 base channels, followed by five residual downsampling blocks:
\begin{equation}
    \mathbf{S}_{l}=E^{s}_{l}(\mathbf{S}_{l-1}),\quad l=1,\ldots,5.
\end{equation}
The channel multipliers are $(1,2,4,8,8,8)$, producing the hierarchy
\begin{equation}
    64\rightarrow128\rightarrow256\rightarrow512\rightarrow512\rightarrow512.
\end{equation}
Each spatial downsampling block uses a stride-2 convolutional residual path, allowing the network to enlarge the receptive field without discarding low-frequency layout information.

The temporal branch starts from a $3\times3\times3$ convolutional stem and applies five downsampling stages:
\begin{equation}
    \mathbf{T}^{3D}_{l}=E^{t}_{l}(\mathbf{T}^{3D}_{l-1}),\quad l=1,\ldots,5.
\end{equation}
The stem uses stride $1$ and padding $(0,1,1)$, whereas each downsampling convolution uses a $3\times3\times3$ kernel, stride $(1,2,2)$, and padding $(0,1,1)$. Thus, temporal depth decreases by two per convolution despite unit temporal stride. Let $n_l$ denote temporal depth after stage $l$, with $l=0$ denoting the stem. For the 20-frame input, $n_0=18$ and $n_l=n_{l-1}-2$, yielding depths $(18,16,14,12,10,8)$ from the stem through stage~5.
Before each downsampling convolution, CBAM is evaluated on the temporal mean:
\begin{equation}
    \bar{\mathbf{T}}_{l-1}
    =
    \frac{1}{n_{l-1}}
    \sum_{d=1}^{n_{l-1}}
    \mathbf{T}^{3D}_{l-1}(:,:,d,:,:).
\end{equation}
Since the implemented CBAM returns a reweighted feature map, the broadcast multiplier is obtained by element-wise division:
\begin{equation}
    \tilde{\mathbf{T}}^{3D}_{l-1}
    =
    \mathbf{T}^{3D}_{l-1}
    \odot
    \frac{\mathrm{CBAM}(\bar{\mathbf{T}}_{l-1})}
    {\bar{\mathbf{T}}_{l-1}+10^{-6}}.
\end{equation}
The multiplier is broadcast over the temporal dimension, and the resulting tensor is passed to the stage convolution.
At the stem and each encoding stage ($l=0,\ldots,5$), temporal attention collapses the 3D feature into a 2D map. Spatial global averaging gives $\mathbf{q}_l\in\mathbb{R}^{B\times C_l\times n_l}$. A pointwise network $\mathcal{H}_l$, comprising two kernel-$1$ 1D convolutions with an intervening ReLU, produces channel-specific scores. Softmax is applied along the temporal dimension independently for each sample and feature channel:
\begin{equation}
\begin{aligned}
    \mathbf{A}_l
    &= \mathrm{softmax}_{d}\!\left(\mathcal{H}_l(\mathbf{q}_l)\right),\\
    \mathbf{T}_l
    &= \sum_{d=1}^{n_l}
       \mathbf{a}_{l,d}\odot\mathbf{T}^{3D}_l(:,:,d,:,:).
\end{aligned}
\end{equation}
Here, $\mathbf{a}_{l,d}$ is the $d$th temporal slice of $\mathbf{A}_l$, broadcast over the spatial dimensions; its sum over $d$ equals one for each sample and feature channel.

\subsubsection{Temporal-Spatial Attention Fusion}
Temporal-Spatial Attention Fusion modules are inserted at stages 2, 4, and 5. At each selected stage, the spatial representation is enhanced by channel attention and the temporal representation is enhanced by spatial attention:
\begin{equation}
    \mathbf{F}_{l}
    =
    \psi_{1\times1}
    \left(
    \mathcal{A}_{c}(\mathbf{S}_{l})
    +
    \mathcal{A}_{s}(\mathbf{T}_{l})
    \right),
\end{equation}
where $\mathcal{A}_{c}$ and $\mathcal{A}_{s}$ denote channel and spatial attention, respectively, and $\psi_{1\times1}$ is a $1\times1$ projection with batch normalization and ReLU. This fusion combines spatial geometry and power features with temporal responses at the selected scales.

\subsubsection{Dual-Skip Decoder and Residual Output Head}
The decoder starts from the deepest fused feature $\mathbf{F}_{5}$ and progressively restores the original resolution through five upsampling stages. At stage $l$, the decoder feature is aligned to the skip resolution by bilinear interpolation and concatenated with compressed spatial and temporal skip features:
\begin{equation}
    \mathbf{D}_{l-1}
    =
    \Gamma_{l}
    \left(
    [
    \mathrm{Up}(\mathbf{D}_{l}),
    \pi_{s}(\mathbf{S}_{l-1}),
    \pi_{t}(\mathbf{T}_{l-1})
    ]
    \right),
\end{equation}
where $\pi_{s}$ and $\pi_{t}$ are $1\times1$ skip-compression projections. 

If a Temporal-Spatial Attention Fusion feature exists at the decoder resolution, it is added through a learnable residual scale initialized to $0.25$:
\begin{equation}
    \mathbf{D}_{l-1}
    \leftarrow
    \mathbf{D}_{l-1}
    +
    \alpha_{f}\mathrm{Up}(\mathbf{F}_{l-1}).
\end{equation}
The final output head uses the configured \texttt{residual} mode. Let $K=\texttt{out\_channels}$ denote the number of input priors, and let $\mathbf{P}$ contain the first $K$ spatial input channels. The released main N28 and N14 configurations use $K=6$, including both PDN planes and all four static power maps, $\mathbf{P}_{i}$, $\mathbf{P}_{s}$, $\mathbf{P}_{\mathrm{sca}}$, and $\mathbf{P}_{\mathrm{all}}$. The head maps the final decoder feature $\mathbf{Z}$ to logits $\mathbf{L}=\mathrm{Conv}_{3\times3}(\mathbf{Z})$, where $\mathbf{L}$ and $\mathbf{P}$ both have shape $B\times K\times H\times W$, and computes
\begin{equation}
    \hat{\mathbf{Y}} = \sum_{c=1}^{K}
    \left( \mathbf{P}_{c}\odot\sigma(\mathbf{L}_{c}) + \mathbf{L}_{c} \right).
\end{equation}
Summation over the $K$ prior channels produces one IR-Drop map per sample, stored as a $B\times H\times W$ tensor. The sigmoid-gated term incorporates the input priors, while the additive residual term allows prediction beyond direct channel weighting.

\subsection{Loss Function}
\subsubsection{Hotspot-Weighted Pixel Regression}
Dynamic IR-Drop labels are heavily imbalanced: most pixels belong to smooth background regions, whereas severe violations occupy a sparse tail. To reduce the bias toward background fitting, the loss constructs a target-dependent hotspot weight:
\begin{equation}
    w_{i}^{(e)} = 1 + s_{e}\lambda_{h} y_{i}^{\gamma},
\end{equation}
where $e$ is the epoch index, $y_{i}$ is the normalized ground-truth IR-Drop value, $\lambda_{h}=0.5$, and $\gamma=1.0$ in the main configurations. The schedule coefficient $s_{e}$ is linearly ramped from epoch $e_{\mathrm{start}}$ over $E_{\mathrm{ramp}}$ training epochs:
\begin{equation}
    s_{e} =
    \begin{cases}
    0, & e < e_{\mathrm{start}},\\
    \min\left(1,\frac{e-e_{\mathrm{start}}+1}{E_{\mathrm{ramp}}}\right), & e\ge e_{\mathrm{start}}.
    \end{cases}
\end{equation}
Thus, early training first learns a stable global regression surface, and hotspot emphasis is gradually introduced over $E_{\mathrm{ramp}}$ epochs.
In the released main configurations, $e_{\mathrm{start}}=15$ and $E_{\mathrm{ramp}}=80$.

To prevent the hotspot term from changing the global loss magnitude, the weight map is normalized by its mean:
\begin{equation}
    \tilde{w}_{i}^{(e)}
    =
    \frac{w_{i}^{(e)}}
    {\frac{1}{N}\sum_{j=1}^{N}w_{j}^{(e)}+\epsilon}.
\end{equation}
The weighted pixel loss is
\begin{equation}
    \mathcal{L}_{\mathrm{pix}} = \frac{
    \sum_{i=1}^{N}
    \tilde{w}_{i}^{(e)}
    |\hat{y}_{i}-y_{i}|
    }
    {
    \sum_{i=1}^{N}\tilde{w}_{i}^{(e)}+\epsilon
    }.
\end{equation}

\subsubsection{Sobel Edge Consistency}
To improve hotspot boundary localization, the loss further includes a Sobel-gradient consistency term. For an IR-Drop map $\mathbf{Y}$, the gradient magnitude is
\begin{equation}
    \mathcal{G}(\mathbf{Y}) =
    \sqrt{(\mathbf{K}_{x}*\mathbf{Y})^{2} + (\mathbf{K}_{y}*\mathbf{Y})^{2} + \epsilon
    },
\end{equation}
where $\mathbf{K}_{x}$ and $\mathbf{K}_{y}$ are horizontal and vertical Sobel kernels. The edge loss is
\begin{equation}
    \mathcal{L}_{\mathrm{edge}}
    =
    \left\|
    \mathcal{G}(\hat{\mathbf{Y}})
    -
    \mathcal{G}(\mathbf{Y})
    \right\|_{1}.
\end{equation}
The final objective is
$ \mathcal{L} = \mathcal{L}_{\mathrm{pix}} + \lambda_{e}\mathcal{L}_{\mathrm{edge}} $, with $\lambda_{e}=0.1$.

\section{Experimental Results}
In this section, we benchmark the proposed framework on large-scale public datasets and conduct ablation studies to quantify the contribution of key architectural designs. We first detail the experimental setup, then present comparative and ablation results to validate both predictive performance and the soundness of the network architecture.
\subsection{Experimental Settings}

\subsubsection{Environment Setups}
The proposed framework was implemented in Python 3.12 using PyTorch 2.8.0 and accelerated by CUDA 12.8. All experiments were performed on a server running Ubuntu 22.04, equipped with an Intel Xeon Platinum 8470Q CPU and an NVIDIA RTX PRO 6000 GPU.
\subsubsection{Datasets}
To evaluate the effectiveness and cross-node generalization capability of the proposed framework, experiments are conducted on two benchmark datasets, CircuitNet-N28 \cite{chai2023circuitnet} and CircuitNet-N14 \cite{jiang2024circuitnet}, corresponding to 28-nm planar CMOS and 14-nm FinFET technologies, respectively. The detailed statistics of both datasets are summarized in \Cref{tab:dataset}.

\noindent \textbf{CircuitNet-N28.} CircuitNet-N28 contains six RTL designs, where four designs are used for training and two for testing, resulting in 7,078 training samples and 3,164 testing samples.

\noindent \textbf{CircuitNet-N14.} CircuitNet-N14 includes eight designs implemented under 14-nm FinFET technology, exhibiting greater diversity in floorplan organization, routing complexity, and PDN structures. Seven designs are used for training (7,335 samples), while one design is reserved for testing (3,456 samples), enabling evaluation under stronger cross-design generalization scenarios.

\subsubsection{Implementation Details}
We implement the proposed framework on both CircuitNet-N28 and CircuitNet-N14 benchmark datasets.
All main TSDE experiments are trained for 150 epochs with a batch size of 16.
The model is optimized using the AdamW optimizer with $\beta_1 = 0.9$ and $\beta_2 = 0.999$.
The initial learning rate is set to $2.0 \times 10^{-4}$ and is decayed following a cosine annealing schedule to $1.0 \times 10^{-7}$ over 150 epochs. The total training time does not exceed 9 h.
A weight decay of $1.0 \times 10^{-2}$ is applied for regularization.
For data preprocessing, PDN geometry is rasterized from DEF routing files and concatenated with static and temporal power maps.
Each input channel is normalized using min-max scaling and resized to $256 \times 256$ via area interpolation.
The model outputs an IR-Drop map at the same spatial resolution as the input layout, ensuring spatial alignment and physical consistency.
During training, random horizontal and vertical flipping is applied to both input features and ground-truth labels for data augmentation.

\begin{table}[!t]
    \centering
    \setlength{\tabcolsep}{3pt}
    \renewcommand{\arraystretch}{1.15}
    \caption{Statistics of CircuitNet-N28 and CircuitNet-N14 datasets.}
    \label{tab:dataset}
    \resizebox{\columnwidth}{!}{%
    \begin{tabular}{cccccc}
    \toprule
    \multicolumn{1}{c}{Dataset} & Split & Samples & Design & Cells & Nets \\
    \midrule
    
    \multirow{6}{*}{N28}
    & \multirow{4}{*}{Train} & \multirow{4}{*}{7,078}
        & RISCY-a      & 45,717  & 47,759  \\
    & &
        & RISCY-FPU-a  & 65,793  & 68,351  \\
    & &
        & RISCY-b      & 31,311  & 33,970  \\
    & &
        & RISCY-FPU-b  & 51,126  & 54,327  \\
    \cmidrule(lr){2-6}
    & \multirow{2}{*}{Test}  & \multirow{2}{*}{3,164}
        & zero-riscy-a & 34,299  & 33,970  \\
    & &
        & zero-riscy-b & 20,946  & 22,692  \\
    \cmidrule(lr){1-6}
    
    \multirow{8}{*}{N14}
    & \multirow{7}{*}{Train} & \multirow{7}{*}{7,335}
        & RISCY-FPU     & 65,464    & 66,903    \\
    & &
        & zero-riscy    & 35,969    & 36,225    \\
    & &
        & OpenC910-1    & 754,981   & 766,436   \\
    & &
        & Vortex-large  & 1,018,221 & 1,107,255 \\
    & &
        & Vortex-small  & 113,961   & 124,058   \\
    & &
        & NVDLA-large   & 1,478,865 & 1,637,556 \\
    & &
        & NVDLA-small   & 270,072   & 285,465   \\
    \cmidrule(lr){2-6}
    & Test  & 3,456
        & RISCY         & 46,184    & 47,233    \\
    \bottomrule
    \end{tabular}}
\end{table}

\subsection{Evaluation Metrics}
We evaluate the proposed method using a set of pixel-level and statistical metrics tailored for IR-Drop map prediction. Let $x$ and $y$ denote the predicted and ground-truth IR-Drop maps, respectively. For metric computation, both maps are flattened into $N$-dimensional vectors, where $y_{\max}$ and $y_{\min}$ denote the dynamic range of $y$. We adopt dataset-specific metric suites to ensure fair comparison under different evaluation protocols.

\noindent\textbf{CircuitNet-N28.} For CircuitNet-N28, we follow the evaluation protocol in recent IR-Drop prediction studies \cite{chhabria2021mavirec,wang2024maunet,zhao2024pdnnet,yang2025ctsnet,fu2025fast} and report normalized mean absolute error (NMAE), normalized root mean square error (NRMS), coefficient of determination ($R^2$), F1 score for top-10\% hotspot detection, structural similarity index measure (SSIM), and Pearson correlation. 
NMAE is defined as:
\begin{equation}
\text{NMAE}(x,y) = \frac{1}{N}\sum_{i=0}^{N-1}\frac{|x_i - y_i|}{y_{\max} - y_{\min}}.
\end{equation}
NRMS is defined as:
\begin{equation}
\text{NRMS}(x,y) = \frac{\|x - y\|_2}{(y_{\max} - y_{\min})\sqrt{N}}.
\end{equation}
Pearson correlation follows the definition given in the CircuitNet-N14 subsection below.
The $R^2$ is computed as:
\begin{equation}
R^2 = 1 - \frac{\sum_{i=0}^{N-1}(x_i - y_i)^2}{\sum_{i=0}^{N-1}(y_i - \bar{y})^2},
\end{equation}
where $\bar{y}$ denotes the mean of $y$.
For hotspot detection, both the ground-truth and predicted IR-Drop maps are converted into binary hotspot masks by selecting the top 10\% highest values within each design; F1 score is then computed as defined in the pixel-level hotspot analysis (\Cref{tab:pixel-tier}).
SSIM is defined as:
\begin{equation}
\text{SSIM}(x,y) = \frac{(2\mu_x\mu_y + C_1)(2\sigma_{xy} + C_2)}{(\mu_x^2 + \mu_y^2 + C_1)(\sigma_x^2 + \sigma_y^2 + C_2)},
\end{equation}
where $\mu_x$ and $\mu_y$ denote the means, $\sigma_x^2$ and $\sigma_y^2$ the variances, $\sigma_{xy}$ the covariance, and $C_1, C_2$ are constants.

\noindent\textbf{CircuitNet-N14.} On CircuitNet-N14, to enable direct comparison with existing methods \cite{fu2025fast,thorat2026gif}, we adopt SSIM, MAE, RMSE, peak signal-to-noise ratio (PSNR), Pearson correlation, and Spearman correlation. SSIM follows the same definition as above, while MAE and RMSE are computed using their standard formulations.
PSNR measures pixel-wise reconstruction quality and is defined as:
\begin{equation}
\text{PSNR} = 10\log_{10}\left(\frac{(y_{\max} - y_{\min})^2}{\text{MSE}}\right),
\end{equation}
where $\text{MSE} = \frac{1}{N}\sum_{i=0}^{N-1}(x_i - y_i)^2$.
Pearson correlation evaluates the linear consistency between predicted and ground-truth IR-Drop maps:
\begin{equation}
\text{Pearson} = \frac{\sum_{i=0}^{N-1}(x_i - \bar{x})(y_i - \bar{y})}{\sqrt{\sum_{i=0}^{N-1}(x_i - \bar{x})^2}\sqrt{\sum_{i=0}^{N-1}(y_i - \bar{y})^2}}.
\end{equation}
where $\bar{x}$ and $\bar{y}$ denote the mean values of $x$ and $y$, respectively.

\begin{table}[t]
    \centering
    \footnotesize
    \setlength{\tabcolsep}{2pt}
    \caption{Performance of the proposed method on CircuitNet-N28.}
    \label{tab:n28_ours}
    \renewcommand{\arraystretch}{1.15}
    \begin{tabular*}{\linewidth}{@{\extracolsep{\fill}}c|cccccc@{}}
    \toprule
    \multicolumn{1}{c|}{Design} & NRMS$\downarrow$ & NMAE$\downarrow$ & F1$\uparrow$ & SSIM$\uparrow$ & $R^2$$\uparrow$  & Pearson$\uparrow$ \\
    \midrule
    zero-riscy-a
        & 0.070 & 0.019 & 0.787 & 0.874 & 0.960 & 0.981 \\
    zero-riscy-b
        & 0.096 & 0.026 & 0.825 & 0.847 & 0.895 & 0.948 \\
    \midrule
    Total
        & 0.079
        & 0.021
        & 0.800
        & 0.864
        & 0.937
        & 0.969 \\
    \bottomrule
    \end{tabular*}
    \vspace{4pt}
    \parbox{\linewidth}{\scriptsize $\downarrow$ indicates lower is better, and $\uparrow$ indicates higher is better.}
\end{table}

\subsection{Dynamic IR-Drop Prediction Results}
We evaluate the proposed framework on CircuitNet-N28 for dynamic IR-Drop prediction. The two held-out test designs, zero-riscy-a and zero-riscy-b, are excluded from training to assess cross-design generalization. We compare against five representative learning-based baselines, including MAVIREC, MAUNet, PDNNet, DuST, and CTSNet. The quantitative results are summarized in \Cref{tab:n28_dynamic} and \Cref{tab:n28_ours}.

As shown in \Cref{tab:n28_ours}, the proposed method achieves consistently low prediction errors on both held-out designs. On zero-riscy-a, it obtains an NRMS of 0.070 and an NMAE of 0.019, while achieving an F1 score of 0.787, an SSIM of 0.874, an $R^2$ of 0.960, and a Pearson correlation of 0.981. On the more challenging zero-riscy-b design, the corresponding values are 0.096, 0.026, 0.825, 0.847, 0.895, and 0.948, respectively.

Over the full N28 test split, our framework achieves an NRMS of 0.079 and an NMAE of 0.021 (\Cref{tab:n28_ours}), together with an F1 score of 0.800, an SSIM of 0.864, an $R^2$ of 0.937, and a Pearson correlation of 0.969. As summarized in \Cref{tab:n28_dynamic}, our method attains the best result among all compared methods on every reported metric. Relative to the strongest NMAE baseline, CTSNet \cite{yang2025ctsnet}, this corresponds to a 12.5\% reduction in NMAE. Compared with DuST \cite{fu2025fast}, it achieves a 16.0\% reduction in NMAE (from 0.025 to 0.021), as well as improvements of 2.6\% in F1, 0.9\% in $R^2$, 3.0\% in SSIM, and 0.5\% in Pearson correlation. These results indicate that grid-aligned PDN features, when combined with spatio-temporal power dynamics, improve IR-Drop prediction under unseen design conditions.

\begin{figure*}[t]
    \centering
    \includegraphics[width=0.8\linewidth]{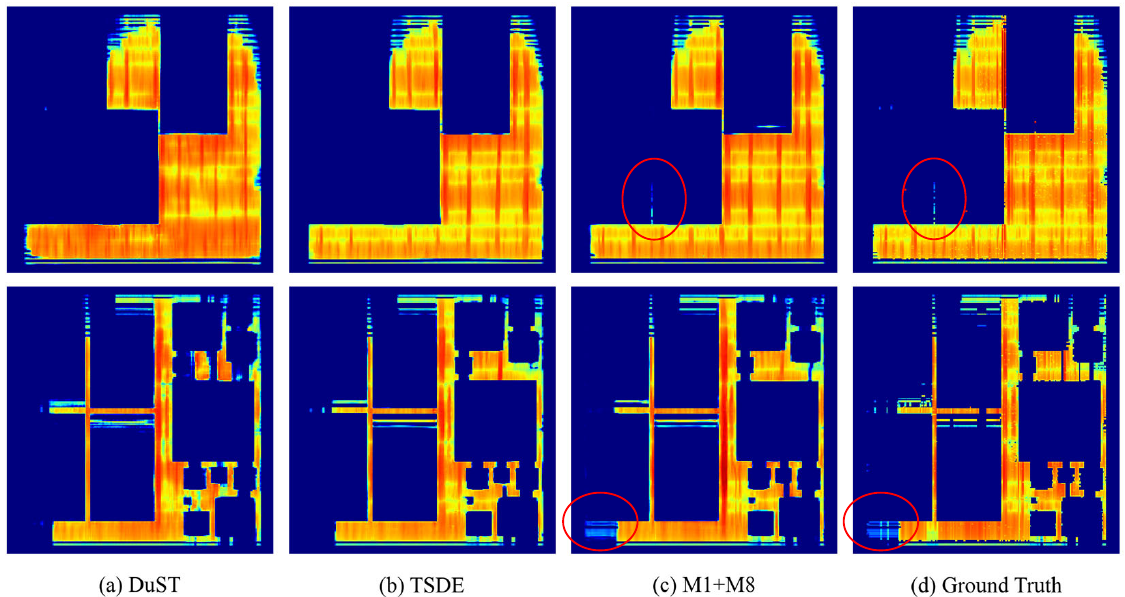}
    \caption{Predicted IR-Drop maps on the CircuitNet-N28 test designs, compared with ground truth and representative baselines.}
    \label{fig:compare_n28}
    
\end{figure*}

To complement the quantitative comparison, \Cref{fig:compare_n28} visualizes the predicted IR-Drop maps alongside the ground truth and representative baselines on the two held-out test designs. The proposed method better preserves hotspot locations and spatial patterns than DuST, consistent with the gains observed in F1, $R^2$, and Pearson correlation.

\begin{table}[t]
    \centering
    \small
    \setlength{\tabcolsep}{3pt}
    \caption{Experimental results on CircuitNet-N28 for dynamic IR-Drop prediction.}
    \renewcommand{\arraystretch}{1.15}
    \label{tab:n28_dynamic}
    \begin{tabular*}{\linewidth}{@{\extracolsep{\fill}}c|ccccc@{}}
    \toprule
    \multirow{1}{*}{Method}
        & NMAE$\downarrow$ & F1$\uparrow$ & SSIM$\uparrow$ & $R^2$$\uparrow$ & Pearson$\uparrow$ \\
    \midrule
    PDNNet \cite{zhao2024pdnnet} & 0.028 & 0.668 & 0.720 & 0.839 & 0.918 \\
    MAVIREC \cite{chhabria2021mavirec} & 0.035 & 0.663 & 0.761 & 0.882 & 0.926 \\
    MAUnet \cite{wang2024maunet} & 0.033 & 0.718 & 0.790 & 0.881 & 0.949 \\
    DuST \cite{fu2025fast} & 0.025 & 0.780 & 0.839 & 0.929 & 0.964 \\
    CTSNet \cite{yang2025ctsnet} & 0.024 & 0.784 & 0.843 & 0.928 & 0.949   \\
    Ours
        & \textcolor{CUHKorange}{0.021}
        & \textcolor{CUHKorange}{0.800}
        & \textcolor{CUHKorange}{0.864}
        & \textcolor{CUHKorange}{0.937}
        & \textcolor{CUHKorange}{0.969} \\
    \bottomrule
    \end{tabular*}

\end{table}

\subsection{Analysis of Runtime}
\begin{figure}[t]
    \centering
    \includegraphics[width=0.95\linewidth]{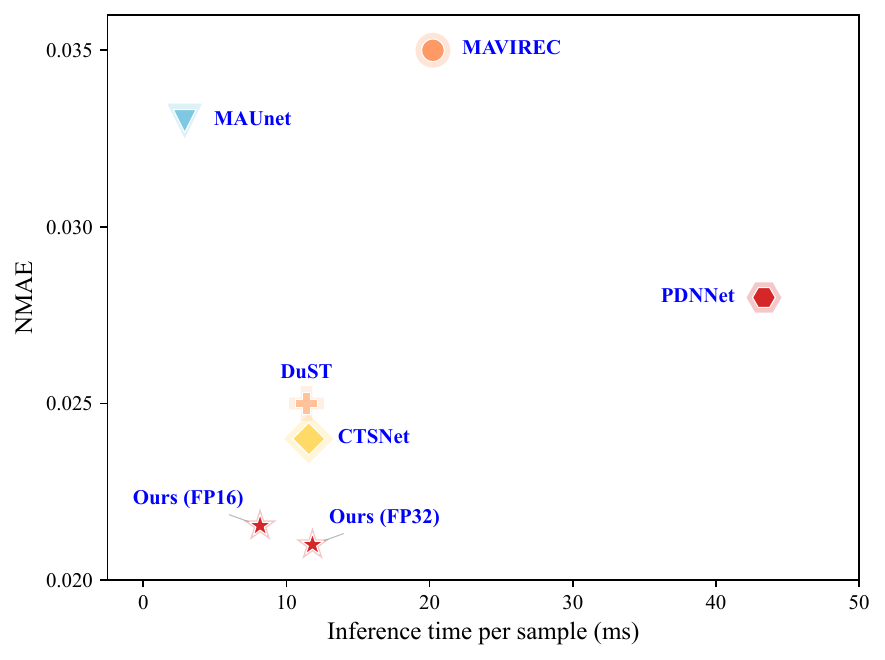}
    \caption{Trade-off between per-sample inference latency and averaged NMAE on CircuitNet-N28.}
    \label{fig:nmae_time}
\end{figure}

In addition to prediction accuracy, computational efficiency is critical for practical integration into EDA flows. \Cref{fig:nmae_time} presents the trade-off between per-sample inference latency and averaged NMAE on CircuitNet-N28, using the same five learning-based baselines as \Cref{tab:n28_dynamic}. The proposed framework lies near the lower-left corner of the accuracy--efficiency plane, achieving an NMAE of 0.021 with a per-sample latency of approximately 11.8 ms under FP32 inference. When FP16 is used, the latency is further reduced to 8.2 ms while maintaining essentially the same NMAE, corresponding to a 1.44 $\times$ speedup without measurable accuracy loss. This small gap between FP32 and FP16 suggests that the proposed model is numerically stable under reduced-precision GPU deployment.

Compared with DuST, our method reduces NMAE by 16.0\% while the inference latency remains consistent. Relative to CTSNet, which achieves an NMAE of 0.024 at 11.6 ms, our approach provides a 12.5\% improvement in accuracy with a comparable inference latency. Among the compared baselines, PDNNet and MAVIREC incur substantially higher inference costs while offering inferior accuracy, whereas MAUNet achieves lower latency at the expense of noticeably worse fidelity. Overall, these results show that the proposed PDN-aware spatio-temporal modeling offers a favorable balance between prediction accuracy and runtime.

\begin{figure*}[t]
    \centering
    \setupSubfigCaption
    \subfloat[NMAE distribution]{\includegraphics[width=0.4\linewidth]{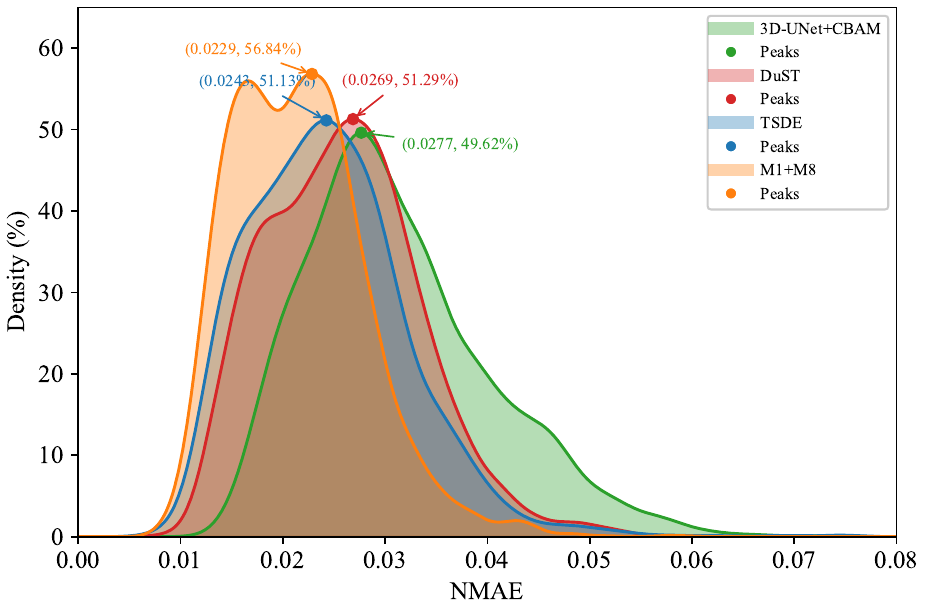}}
    \hspace{0.5em}
    \subfloat[NRMS distribution]{\includegraphics[width=0.4\linewidth]{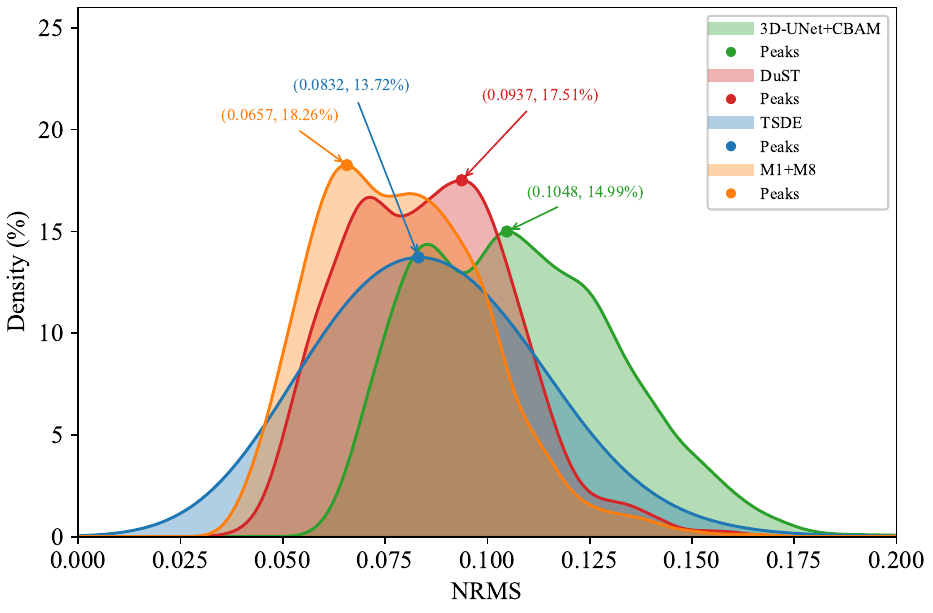}}
    \caption{Per-sample NMAE and NRMS distributions over the CircuitNet-N28 test split for key variants.}
    \label{fig:error_dist}
    
\end{figure*}

\subsection{Ablation Studies}
To isolate the contributions of the proposed spatio-temporal architecture and PDN-aware input representation, we conduct controlled ablation studies on the CircuitNet-N28 test split (3,164 samples). All variants use the same optimizer, learning-rate schedule, data augmentation, and hotspot-aware hybrid loss; only the input feature set and/or network backbone is changed. The results are summarized in \Cref{tab:ablation}.

\subsubsection{Effect of the Spatio-Temporal Dual-Encoder}
To evaluate the benefit of the proposed dual-encoder, we compare TSDE against a 3D U-Net augmented with CBAM under the same 24-channel power-only input. As shown in rows (a) and (b) of \Cref{tab:ablation}, replacing CBAM with TSDE reduces NRMS and NMAE from 0.1080 and 0.0312 to 0.0854 and 0.0240, respectively, corresponding to relative reductions of 20.9\% and 23.1\%. SSIM and F1 also improve from 0.7983 to 0.8485 and from 0.7182 to 0.7737, respectively, indicating better structural fidelity and hotspot localization. These results suggest that explicitly modeling temporal power dynamics with a dedicated encoder is more effective than relying on spatial attention alone.

\subsubsection{Effect of PDN-Aware Input Features}
With the TSDE backbone fixed, we progressively augment the 24-channel power-only input with physically grounded PDN geometry extracted from DEF SPECIALNETS. Adding the M1 FOLLOWPIN channel reduces NRMS to 0.0808 and NMAE to 0.0228 while improving SSIM to 0.8557, indicating that cell-level supply paths provide important physical cues for IR-Drop estimation. Extending the input with M1+M6 connectivity further lowers NMAE to 0.0220 and increases F1 to 0.7872, while achieving an NRMS of 0.0796 and SSIM of 0.8621, suggesting that intermediate-metal routing mainly refines localized hotspot characterization. Incorporating the M8 STRIPE channel masked by M1 connectivity yields the best overall performance, with NRMS of 0.0793, NMAE of 0.0213, SSIM of 0.8642, and F1 of 0.8004.

Compared with the power-only CBAM baseline in row (a), the full configuration reduces NRMS by 26.6\%. Relative to the power-only TSDE baseline in row (b), the M1+M8 configuration further reduces NRMS by 7.1\%, while improving F1 by 3.5\% and SSIM by 1.9\%. These results indicate that PDN raster features and the dual-encoder architecture provide complementary benefits for dynamic IR-Drop prediction.

To complement the aggregate metrics in \Cref{tab:ablation}, \Cref{fig:error_dist} shows the per-sample NMAE and NRMS distributions over all 3,164 test samples for the key variants and the competitive external baseline DuST \cite{fu2025fast}. The M1+M8 configuration exhibits the leftmost and sharpest peaks in both distributions, confirming lower and more stable errors than TSDE, DuST, and 3D U-Net+CBAM. TSDE already shifts the distributions leftward relative to the CBAM baseline, while the addition of M1+M8 further concentrates the errors in low-error regions. These trends are consistent with the averaged results in \Cref{tab:ablation} and show that the proposed design benefits the full test set rather than a small subset of favorable samples.

\begin{table}[t]
    \centering
    \small
    \setlength{\tabcolsep}{3pt}
    \renewcommand{\arraystretch}{1.15}
    \caption{Ablation study on CircuitNet-N28.}
    \label{tab:ablation}
    \begin{tabular*}{\columnwidth}{@{\extracolsep{\fill}}l|l|cccc@{}}
    \toprule
    Feature & Input & NRMS$\downarrow$ & NMAE$\downarrow$ & SSIM$\uparrow$ & F1$\uparrow$ \\
    \midrule
    \makecell[l]{(a) Power\\(3D U-Net + CBAM)} & 24 ch. & 0.1080 & 0.0312 & 0.7983 & 0.7182 \\
    (b) Power (TSDE) & 24 ch. & 0.0854 & 0.0240 & 0.8485 & 0.7737 \\
    (c) Power (TSDE) + M1 & 25 ch. & 0.0808 & 0.0228 & 0.8557 & 0.7666 \\
    \makecell[l]{(d) Power (TSDE)\\+ M1 + M6} & 26 ch. & 0.0796 & 0.0220 & 0.8621 & 0.7872 \\
    \makecell[l]{(e) Power (TSDE)\\+ M1 + M8} & 26 ch. & \textcolor{CUHKorange}{0.0793} & \textcolor{CUHKorange}{0.0213} & \textcolor{CUHKorange}{0.8642} & \textcolor{CUHKorange}{0.8004} \\
    \bottomrule
    \end{tabular*}
\end{table}

\subsection{Cross-Node Generalization on CircuitNet-N14}
To evaluate cross-node generalization, we conduct the same ablation study on CircuitNet-N14 under a cross-design setting. The N14 configuration replaces the M8 STRIPE channel used in N28 with a TM2 stripe map masked by M1 connectivity to match the FinFET PDN structure. Quantitative results are summarized in \Cref{tab:ablation_n14}.

As shown in \Cref{tab:ablation_n14}, incorporating the M1 FOLLOWPIN channel yields an NRMS of 0.1576, an NMAE of 0.0577, an SSIM of 0.6129, and an F1 score of 0.4803. Compared with the power-only TSDE baseline, this reduces NRMS and NMAE by 6.6\% and 6.3\%, respectively, indicating that cell-level supply rails provide informative physical cues for dynamic IR-Drop prediction. Augmenting the input with M1+M6 connectivity yields marginal improvements across all metrics, with an NRMS of 0.1551, an NMAE of 0.0546, an SSIM of 0.6199, and an F1 score of 0.4909, suggesting that the ultra-sparse M6 layer provides limited complementary benefit on N14. Incorporating the TM2 STRIPE channel masked by M1 connectivity achieves the best overall performance, with an NRMS of 0.1349, an NMAE of 0.0443, an SSIM of 0.6709, and an F1 score of 0.5012. Relative to the M1-only input, the full M1+TM2 configuration reduces NRMS and NMAE by 14.4\% and 23.2\%, respectively, while improving SSIM and F1 by 9.5\% and 4.4\%, highlighting the importance of upper-metal stripe information for modeling global power-delivery behavior in FinFET designs.

Overall, the N14 trend is consistent with that on N28: M1 supply rails provide a strong baseline improvement, intermediate M6 contributes limited benefit, and the node-specific upper-metal stripe channel (TM2) yields the largest gains, demonstrating that the proposed PDN-aware representation generalizes effectively across technology nodes.

\begin{table}[t]
    \centering
    \small
    \setlength{\tabcolsep}{3pt}
    \caption{Ablation study on CircuitNet-N14.}
    \renewcommand{\arraystretch}{1.15}
    \label{tab:ablation_n14}
    \begin{tabular*}{\linewidth}{@{\extracolsep{\fill}}l|l|cccc@{}}
    \toprule
    \multicolumn{1}{c|}{Feature} & \multicolumn{1}{c|}{Input} & \multicolumn{1}{c}{NRMS$\downarrow$} & \multicolumn{1}{c}{NMAE$\downarrow$} & \multicolumn{1}{c}{SSIM$\uparrow$} & \multicolumn{1}{c}{F1$\uparrow$} \\
    \midrule
    (a) Power (TSDE)  & 24 ch. & 0.1688 & 0.0616 & 0.5743 & 0.4557 \\
    (b) Power + M1 & 25 ch. & 0.1576 & 0.0577 & 0.6129 & 0.4803 \\
    (c) Power + M1 + M6 & 26 ch. & 0.1551 & 0.0546 & 0.6199 & 0.4909 \\
    (d) Power + M1 + TM2 & 26 ch. & \textcolor{CUHKorange}{0.1349} & \textcolor{CUHKorange}{0.0443} & \textcolor{CUHKorange}{0.6709} & \textcolor{CUHKorange}{0.5012} \\
    \bottomrule
    \end{tabular*}
\end{table}

\begin{figure*}[t]
    \centering
    \setupSubfigCaption
    \subfloat[FP32]{\includegraphics[width=0.4\linewidth]{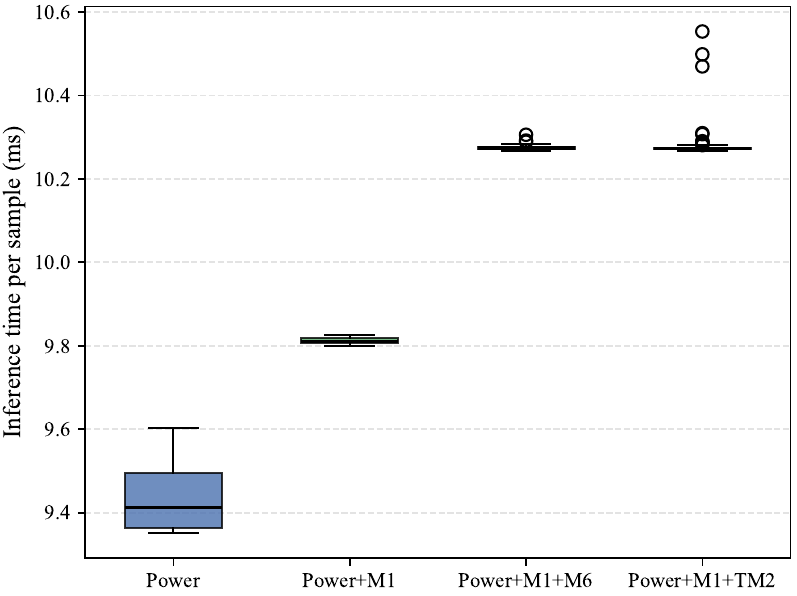}}
    \hspace{1.0em}
    \subfloat[FP16]{\includegraphics[width=0.4\linewidth]{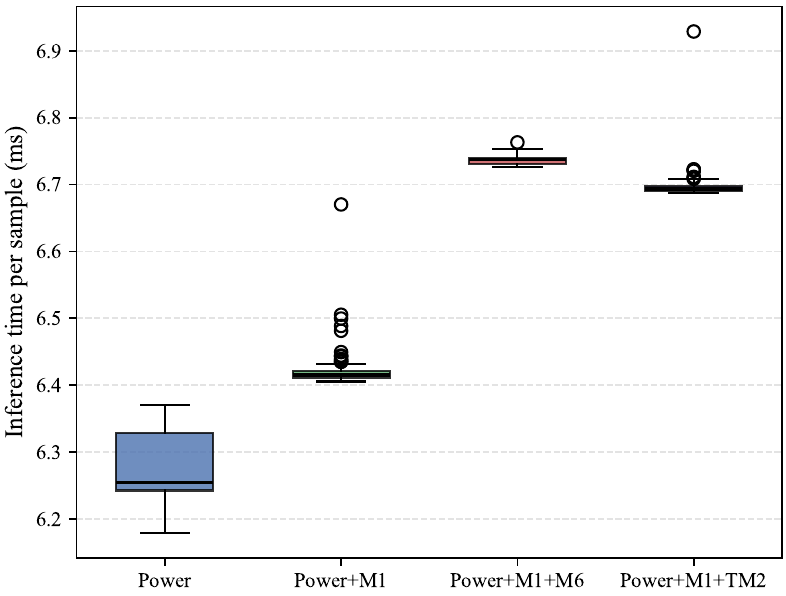}}
    \caption{Per-sample inference latency of ablation variants on CircuitNet-N14 under FP32 and FP16.}
    \label{fig:n14_time}
    
\end{figure*}

\Cref{fig:n14_time} reports the per-sample inference latency of each ablation variant on CircuitNet-N14. As shown in \Cref{tab:ablation_n14} and \Cref{fig:n14_time}, incorporating PDN features incurs only marginal runtime overhead. Adding the M1 channel introduces only a slight latency increase over the power-only baseline, and the best M1+TM2 configuration requires approximately 10.27\,ms under FP32, reflecting only a modest additional cost for processing the supplementary PDN input planes. These trends closely mirror those observed on CircuitNet-N28, confirming that PDN-aware representations provide substantial accuracy gains at negligible computational expense.

Beyond the ablation study, we compare the best N14 configuration (Power + M1 + TM2) with DuST \cite{fu2025fast} and GIF's 34-channel ControlNet baseline \cite{thorat2026gif}. Despite requiring only 26 input channels, the proposed framework achieves the best overall performance on N14, attaining an RMSE of 0.1355 and a Pearson correlation of 0.9485 while substantially outperforming DuST across all evaluation metrics. Relative to DuST, PSNR and SSIM are improved by 10.98\% and 13.00\%, whereas MAE and RMSE are reduced by 31.21\% and 17.88\%, respectively. The negligible difference between FP32 and FP16 inference further demonstrates the numerical stability and practical efficiency of the proposed framework.

We also assess the model under FP16 inference. As shown in \Cref{fig:n14_time}, adopting FP16 reduces the per-sample latency of the best configuration from 10.27\,ms to 6.70\,ms, achieving a 34.8\% speedup. On CircuitNet-N28, the rounded latencies of 11.8\,ms (FP32) and 8.2\,ms (FP16) imply a 30.5\% reduction in latency. Importantly, FP16 maintains, and in some cases slightly improves, all five evaluation metrics relative to FP32. These results highlight the numerical stability of the framework and its suitability for high-efficiency reduced-precision GPU deployment.

\begin{table}[t]
    \centering
    \small
    \setlength{\tabcolsep}{3pt}
    \renewcommand{\arraystretch}{1.15}
    \caption{Comparison with prior work on CircuitNet-N14.}
    \label{tab:n14_compare}
    \resizebox{\linewidth}{!}{%
    \begin{tabular}{l|ccccc}
    \toprule
    \multicolumn{1}{c|}{Method} & \multicolumn{1}{c}{PSNR$\uparrow$} & \multicolumn{1}{c}{SSIM$\uparrow$} & \multicolumn{1}{c}{MAE$\downarrow$} & \multicolumn{1}{c}{RMSE$\downarrow$} & \multicolumn{1}{c}{Pearson$\uparrow$} \\
    \midrule
    GIF (34-ch ControlNet) & 14.987 & 0.558 & 0.0667 & 0.179 & 0.911 \\
    DuST & 15.801  & 0.594 & 0.0644 & 0.165 & 0.925 \\
    Ours (M1+TM2 FP32) & \textcolor{CUHKorange}{17.5343} & 0.6709 & \textcolor{CUHKorange}{0.0443} & \textcolor{CUHKorange}{0.1355} & \textcolor{CUHKorange}{0.9485} \\
    Ours (M1+TM2 FP16) & 17.5312 & \textcolor{CUHKorange}{0.6710} & 0.0443 & 0.1356 & 0.9485 \\
    \midrule
    Improve ratio (vs DuST) & +10.98\% & +13.00\% & +31.21\% & +17.88\% & +2.54\% \\
    \bottomrule
    \end{tabular}}
\end{table}

\section{Conclusion}
This paper presents a PDN-aware spatio-temporal framework that combines grid-aligned M1 FOLLOWPIN and node-specific upper-metal geometry with static and temporal power maps. The dual-encoder network and hotspot-aware objective yield improved prediction accuracy over the compared baselines, with millisecond-scale model inference on the evaluated CircuitNet datasets. The backbone and input ablations support the combined pipeline under these settings, while the M1-only variant illustrates a trade-off between overall regression error and hotspot F1. Separate evaluation on CircuitNet-N28 and CircuitNet-N14 supports the representation strategy with node-specific upper-metal selection. The current geometric maps omit explicit via and inter-layer connectivity, and their association with power demand is not isolated by the reported feature analysis. Evaluation remains limited to CircuitNet layouts, including the held-out RISCY design on N14. Future work should examine finer-grained electrical connectivity and broader industrial layouts and workloads.
\balance
\bibliographystyle{elsarticle-num}
\bibliography{ref/Ref}
\end{document}